\documentclass[journal,twoside]{IEEEtran}
\usepackage{cite}
\usepackage{amsmath,amssymb,amsfonts}
\usepackage{graphicx}
\usepackage{array}
\usepackage{stfloats}
\usepackage{xcolor}
\definecolor{nblue}{RGB}{0,60,140} % was provided by the magazine class

\usepackage{hyperref}
\hypersetup{colorlinks,
      linkcolor=nblue,
      citecolor=nblue,
      urlcolor=nblue,
      filecolor=nblue,
      pdftitle={NeuroCIM---Neuromorphic-Controlled Intelligent Metasurfaces: Architecture, Design, and Research Challenges}}

\begin{document}

\title{NeuroCIM---Neuromorphic-Controlled Intelligent\\ Metasurfaces: Architecture, Design,\\ and Research Challenges}

% [TODO before submission] IEEE membership grades go after each name in the form
% Name,~\IEEEmembership{Member,~IEEE}. The grades in the old draft were inconsistent between
% the author list and the biographies, so they are left out here.
\author{Aris Karampelas Timotijevic, Alexandros Pitilakis, Traianos Yioultsis, Minas Dasygenis, Christos G. Tsinos, Stylianos E. Trevlakis, Alexandros Katsios, Alexandros-Apostolos A. Boulogeorgos, and Theodoros A. Tsiftsis%
% [TODO after acceptance] \thanks{Manuscript received XX XXXX XXXX; revised XX XXXX XXXX; accepted XX XXXX XXXX.}%
\thanks{This work was supported by the research project NEURONAS, implemented in the framework of the H.F.R.I. call ``3rd Call for H.F.R.I.'s Research Projects to Support Faculty Members \& Researchers'' (H.F.R.I. Project Number: 25726).}%
% [TODO before submission] Name the corresponding author: \thanks{\textit{(Corresponding author: XXXX.)}}%
\thanks{Aris Karampelas Timotijevic and Theodoros A. Tsiftsis are with the Department of Informatics \& Telecommunications, University of Thessaly, Lamia 35100, Greece (e-mail: \{akarampel, tsiftsis\}@uth.gr).}%
\thanks{Alexandros Pitilakis and Traianos Yioultsis are with the School of Electrical \& Computer Engineering, Aristotle University of Thessaloniki, Thessaloniki 54124, Greece (e-mail: \{alexpiti, traianos\}@auth.gr).}%
\thanks{Minas Dasygenis is with the Department of Electrical and Computer Engineering, University of Western Macedonia, Kozani 50100, Greece (e-mail: mdasygenis@uowm.gr).}%
\thanks{Christos G. Tsinos is with the Department of Informatics \& Telecommunications, National \& Kapodistrian University of Athens, Evripus Campus, 34400, Greece (e-mail: ctsinos@di.uoa.gr).}%
\thanks{Stylianos E. Trevlakis is with the Department of Research and Development, InnoCube P.C., Thessaloniki 55534, Greece (e-mail: trevlakis@innocube.org).}%
\thanks{Alexandros Katsios and Alexandros-Apostolos A. Boulogeorgos are with the Department of Electrical and Computer Engineering, Democritus University of Thrace, Xanthi 69100, Greece (e-mail: katsios.alexandros@outlook.com; abouloge@ee.duth.gr).}%
}

% [TODO before submission] Fill in the target journal.
% \markboth{IEEE Transactions on XXXX,~Vol.~XX, No.~XX, XXXX~XXXX}%
% {Karampelas Timotijevic \MakeLowercase{\textit{et al.}}: Neuromorphic-Controlled Intelligent Metasurfaces}

% [TODO after acceptance] Publisher ID line:
% \IEEEpubid{XXXX-XXXX~\copyright~XXXX IEEE. Personal use is permitted, but republication/redistribution requires IEEE permission.}

\maketitle

\begin{abstract}
Reconfigurable intelligent surfaces (RISs) can turn the wireless propagation environment into a programmable resource; yet, most RIS prototypes still struggle to follow mobile users. The bottleneck is rarely the metasurface itself, whose tunable elements settle within a few to about a hundred nanoseconds, but the control unit that has to sense the channel, infer a new configuration, and drive hundreds of elements, often by running energy-hungry neural networks on microcontrollers, field-programmable gate arrays, or graphics processors. This article presents NeuroCIM (neuromorphic-controlled intelligent metasurface), an architecture in which a neuromorphic processing unit (NPU) takes over the inference of the central RIS controller and closes the sense--infer--actuate loop with event-driven spiking neural networks (SNNs) and spiking reinforcement learning (SRL). We identify four use cases, namely hyper-reliable links for mobile users, coverage expansion, secure connectivity, and sensing-assisted operation, relate them to Internet of Things (IoT) deployments and to the IMT-2030 usage scenarios, and detail the building blocks of the architecture: a reconfigurable metasurface, a modular switching circuit of daisy-chained tiles, and a physics-aware SNN/SRL software stack designed to predict the positions of mobile users and blockers. An indicative estimate for channel-based user positioning, the first of these functions that we evaluate, suggests that a convolutional SNN needs about a quarter of the inference energy of an equally sized convolutional neural network, at about twice its positioning error. We close with the open challenges toward deployable neuromorphic-controlled intelligent metasurfaces.
\end{abstract}

% [TODO before submission] Index Terms are new (the magazine version had none); check them.

%=====================================================================
\section{Introduction}
%=====================================================================

\IEEEPARstart{A}{ccording} to the November 2026 Ericsson Mobility Report, global mobile network data traffic exceeded 229~EB per month in the third quarter of 2026, a 22\% increase over the same period of 2025, and it is projected to reach about 582~EB per month by the end of 2032, when 6G subscriptions are expected to number 590 million~\cite{ericsson_emr_2026}. The IMT-2030 framework of the ITU-R defines six usage scenarios for 6G, namely immersive communication, hyper-reliable and low-latency communication (HRLLC), massive communication, ubiquitous connectivity, artificial intelligence (AI) and communication, and integrated sensing and communication (ISAC), with research targets that include over-the-air latency of 0.1--1~ms, reliability of up to $1-10^{-7}$, positioning accuracy of 1--10~cm, and mobility of up to 1000~km/h~\cite{itu_m2160_2023}. Reaching these targets with the main tools of 5G, i.e., network densification, massive multiple-input multiple-output (MIMO), and millimeter-wave (mmWave) communications, is increasingly costly: large antenna arrays require many power-hungry radio frequency (RF) chains, while mmWave links are fragile to blockage~\cite{basharat_reconfigurable_2021}.

\begin{figure*}[!t]
\centering
\includegraphics[width=0.95\textwidth]{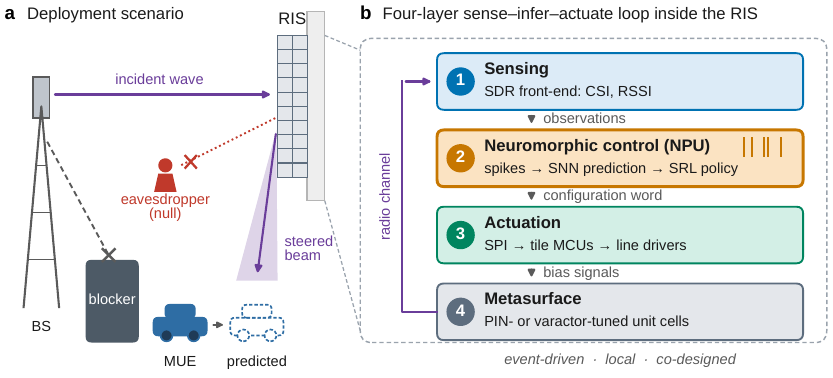}
\caption{Overview of the NeuroCIM architecture: (a)~deployment scenario; (b)~four-layer control loop inside the RIS.}\label{fig:nutshell}
\end{figure*}

Reconfigurable intelligent surfaces (RISs) tackle the problem from the propagation side~\cite{basharat_reconfigurable_2021}. An RIS is a planar metasurface of sub-wavelength, electrically tunable elements that adjust the phase, amplitude, or polarization of the impinging wave, acting as an electromagnetic (EM) mirror that is not bound by Snell's law. Being nearly passive, an RIS can restore non-line-of-sight (NLoS) links, extend coverage, and shape interference at a fraction of the energy and cost of an active relay. The technology has also entered pre-standardization: the ETSI Industry Specification Group on RIS has catalogued its use cases, deployment scenarios, and requirements~\cite{etsi_gr_ris001_2025}.

The practical value of an RIS, however, depends on how fast and how cheaply it can be reconfigured. ETSI distinguishes reconfiguration rates ranging from quasi-static, i.e., above tens of seconds, to very high, i.e., below 1~ms~\cite{etsi_gr_ris001_2025}, and at vehicular speeds the channel coherence time drops from a few milliseconds in sub-6~GHz bands to a few hundred microseconds at mmWave frequencies. The tunable elements are not the limiting factor, as PIN and varactor diodes settle within a few to about a hundred nanoseconds. The limiting factor is the control unit, which must sense the channel, infer a new configuration, often with a neural network, and drive hundreds of elements. The controllers used in RIS prototypes so far, built on application-specific integrated circuits (ASICs), field-programmable gate arrays (FPGAs), central processing units (CPUs), or graphics processing units (GPUs), either respond within microseconds to milliseconds or draw up to hundreds of watts~\cite{tsinos_neuroris_2024}. As a result, conventional RISs struggle to serve mobile user equipment (MUE), and the problem worsens when learning-based beam tracking has to predict the future positions of fast-moving users.

Neuromorphic computing offers a way forward. Neuromorphic processing units (NPUs) execute spiking neural networks (SNNs), in which neurons exchange sparse binary events and computation takes place only when spikes occur. Memory and processing are co-located in neurosynaptic cores, so that data movement is minimal and power consumption is typically in the milliwatt range~\cite{davies_advancing_2021, karamimanesh_fpga_2025}. The use of SNNs in wireless systems has grown quickly over the last two years. An SNN-based framework matched full-precision deep-learning baselines in MIMO beamforming and channel estimation with about an order of magnitude less computational energy~\cite{liu_spikacom_2025}. SNNs for sensing-aided mmWave beam prediction outperformed artificial neural networks (ANNs) of comparable energy when camera or multimodal inputs were used, though not for position-only inputs~\cite{nguyen_snnbeam_2026}. A single SNN receiver jointly decoded data and detected a target in a standard-compliant ISAC link supported by an RIS~\cite{park_nisac_2026}. On the RIS side, the NeuroRIS concept first proposed an SNN-based controller for phase-shift design~\cite{tsinos_neuroris_2024}, and spiking reinforcement learning (SRL) was demonstrated for RIS phase adaptation in a digital twin~\cite{chrysovergis_srl_2025}. These works, however, treat the neuromorphic processor as an algorithmic substitute and leave open how the metasurface, its switching circuitry, and a neuromorphic controller should be designed together.

Motivated by this gap, this article presents NeuroCIM, an architecture for neuromorphic-controlled intelligent metasurfaces, in which an NPU takes over the inference of the central RIS controller, while simple microcontrollers on the surface only set its elements (Fig.~\ref{fig:nutshell}). The contributions are fourfold:
\begin{itemize}
\item We identify the 6G and IoT use cases in which a fast, low-power RIS controller makes a difference, and map them to the IMT-2030 usage scenarios.
\item We describe the NeuroCIM hardware and software architecture, from the sensing front-end and the NPU to the switching circuit and the metasurface.
\item We outline the design principles of its building blocks and illustrate them with an EM case study of the metasurface and an indicative estimate of the energy efficiency (EE) of spiking user positioning.
\item We discuss the open challenges toward deployable neuromorphic-controlled RISs.
\end{itemize}

%=====================================================================
\section{NeuroCIM 6G Use Cases and Application Scenarios}\label{sec:usecases}
%=====================================================================

A fast and frugal RIS controller is not equally valuable in every deployment. For static users served by a quasi-statically configured RIS, a conventional microcontroller is sufficient. The case for an NPU emerges when the configuration must follow rapidly changing conditions, when many RISs must operate under tight power budgets, or when the controller must react to sporadic events. Table~\ref{tab:usecases} maps the four use cases targeted by NeuroCIM to the IMT-2030 usage scenarios~\cite{itu_m2160_2023} and summarizes the role of the neuromorphic controller in each.

\begin{table*}[!t]
\centering
\caption{NeuroCIM use cases and the IMT-2030 usage scenarios they serve.}
\label{tab:usecases}
\footnotesize
\renewcommand{\arraystretch}{1.2}
\setlength{\tabcolsep}{3pt}
\begin{tabular}{>{\raggedright\arraybackslash}p{0.14\textwidth} >{\raggedright\arraybackslash}p{0.13\textwidth} >{\raggedright\arraybackslash}p{0.19\textwidth} >{\raggedright\arraybackslash}p{0.235\textwidth} >{\raggedright\arraybackslash}p{0.235\textwidth}}
\hline
\textbf{Use case} & \textbf{IMT-2030 scenario} & \textbf{Example applications} & \textbf{Why the RIS controller matters} & \textbf{NeuroCIM enabler} \\
\hline
Hyper-reliable links for mobile users & HRLLC & Industrial IoT (AGVs, collaborative robots), connected vehicles, tele-operation, extended reality & RIS configuration must follow user mobility and blockage; 0.1--1~ms over-the-air latency and up to $1-10^{-7}$ reliability & SNN prediction of MUE and blocker positions; proactive beam tracking \\
Coverage expansion & Ubiquitous connectivity & NLoS street canyons, outdoor-to-indoor links, rural fill-in, low-power IoT sensors & Many surfaces on facades, lamp posts, and windows with tight power budgets & Milliwatt-class, event-driven NPU; reconfiguration only when conditions change; modular tiles that follow the mounting surface \\
Secure connectivity & HRLLC, ubiquitous connectivity & E-health, industrial control, public safety & Secure configuration must track both legitimate users and eavesdroppers & SRL for the security--reliability trade-off; event-driven reaction to anomalies \\
Sensing-assisted operation & ISAC, AI and communication & Positioning, blocker detection, digital twins & 1--10~cm positioning target; the controller already infers user positions & On-NPU spiking positioning; RIS-created observation paths \\
\hline
\end{tabular}
\end{table*}

\subsection{Hyper-Reliable Links for Mobile Users}
Industrial IoT devices, such as automated guided vehicles (AGVs) and collaborative robots in Industry~5.0 factories, as well as connected vehicles, tele-operation, and extended reality, require links that survive both mobility and blockage, which is exactly where mmWave and upper mid-band links are most fragile. ETSI notes, for instance, that users on high-speed trains may travel at 350~km/h and that dynamically reconfigurable RIS phase profiles are needed for fast beam tracking~\cite{etsi_gr_ris001_2025}. In NeuroCIM, the NPU runs SNNs that estimate and predict the positions of the MUE and of potential blockers from received signal strength indicators (RSSIs) or channel state information (CSI), and pre-configures the RIS before a blockage occurs, instead of reacting after the link has failed (Fig.~\ref{fig:nutshell}(a)). Event-driven processing fits this task naturally: when the channel is stable, few spikes are generated and the controller is nearly idle, whereas a sudden change triggers inference and reconfiguration within the NPU latency. On a factory floor, for instance, an AGV moving at 2~m/s covers about 20~cm, roughly the positioning error of the spiking model of the indicative example below, in 100~ms; tracking 50 AGVs at that rate takes 500 position inferences per second, i.e., about 56~mW with the spiking model and 220~mW with its non-spiking counterpart.

\subsection{Coverage Expansion and Ubiquitous Connectivity}
RISs are attractive for filling coverage holes in street canyons, in outdoor-to-indoor links, and in rural or sparsely served areas, where densifying active base stations is uneconomical~\cite{etsi_gr_ris001_2025}. Such deployments imply many surfaces, often mounted on facades, lamp posts, or windows without a convenient power supply, and many of the devices they serve are low-power IoT sensors. Because the metasurface itself consumes little power, the controller and its driver circuitry account for a large share of the RIS power budget. A milliwatt-class NPU that reconfigures the surface only when traffic or blockage conditions change makes battery-powered or energy-harvesting RISs a realistic option and supports the sustainability goals of IMT-2030.

\subsection{Secure Connectivity}
The broadcast nature of the wireless medium exposes legitimate links to eavesdropping and jamming. An RIS can redirect reflected energy toward a trusted region and away from suspected eavesdroppers, while an adversary might equally deploy its own RIS to strengthen an eavesdropping link~\cite{etsi_gr_ris001_2025}. In NeuroCIM, the RIS configuration targets the secrecy rate of the legitimate MUEs, steering energy toward them and placing radiation nulls toward suspected eavesdroppers, as in Fig.~\ref{fig:nutshell}(a). We assume that an eavesdropper either transmits, e.g., as a registered but untrusted device whose CSI the controller observes, or is confined to a known region; locating purely passive eavesdroppers remains open. Since both the legitimate users and the eavesdroppers move, the secure configuration must be updated as fast as the beam-tracking one. SRL policies can learn the resulting security--reliability trade-off online, while the event-driven NPU reacts to anomalies such as sudden jamming.

\subsection{Sensing-Assisted Operation}
Centimeter-level positioning and wide-area sensing are among the new capabilities of IMT-2030~\cite{itu_m2160_2023}. An RIS controller that already estimates user and blocker positions from CSI effectively becomes a sensing node: its position estimates drive beam management, and the RIS can in turn create additional observation paths for sensing~\cite{park_nisac_2026}. NeuroCIM treats positioning as a first-class inference task of the NPU (see the indicative example below), which places the RIS controller at the intersection of the ISAC and the AI-and-communication scenarios.

%=====================================================================
\section{The NeuroCIM Architecture}\label{sec:architecture}
%=====================================================================

Although the four use cases above address different 6G requirements, they share a common challenge: the RIS must continuously adapt its EM response to changes in the surrounding wireless environment, while operating under strict latency and energy constraints. This calls for a controller capable of processing channel observations, predicting environmental changes, and updating the metasurface configuration locally and efficiently. NeuroCIM addresses this common requirement through a neuromorphic sense--infer--actuate architecture, described next.

\subsection{Concept and Control Loop}
NeuroCIM organizes an intelligent metasurface into four layers that together close a sense--infer--actuate loop at the RIS itself (Fig.~\ref{fig:nutshell}(b)):
\begin{enumerate}
\item a \emph{sensing layer}, e.g., a software-defined radio (SDR) front-end, collects channel observations in the form of RSSIs or CSI;
\item a \emph{neuromorphic control layer}, i.e., the NPU, encodes the observations into spikes and runs the SNN and SRL models that estimate the positions of MUEs and blockers, predict their evolution, and select the RIS configuration;
\item an \emph{actuation layer}, i.e., the switching circuit, converts the NPU decision into bias signals for the tunable elements; and
\item the \emph{metasurface layer} reshapes the impinging wave accordingly.
\end{enumerate}
The layers interact only through well-defined interfaces, namely channel observations, configuration words, and bias signals, so that each layer can be realized with different technologies without changing the others.

\begin{figure*}[!t]
\centering
\includegraphics[width=0.95\textwidth]{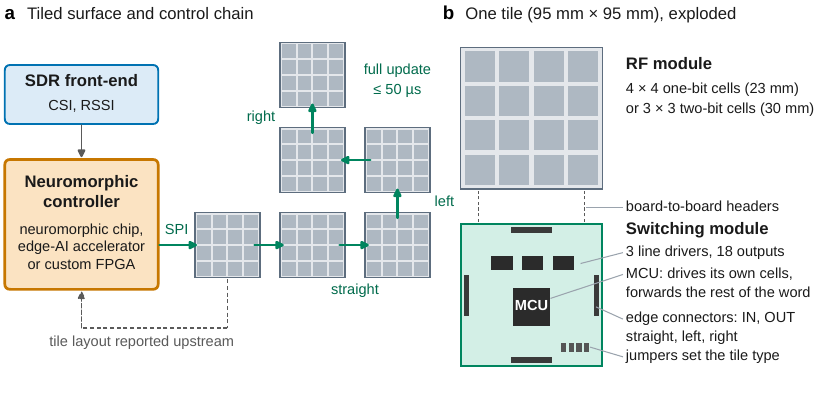}
\caption{Reference implementation of the actuation and metasurface layers: (a)~daisy-chained tiles; (b)~one tile (not to scale).}
\label{fig:hw}
\end{figure*}

Three properties distinguish this loop from conventional RIS control. First, it is \emph{event-driven}: computation and actuation take place when the observations change, not at a fixed clock rate, so that energy is spent only when there is information to process. Second, it is \emph{local}: inference, and in the long run learning, runs on the RIS, which removes the round trip to a base station or cloud server for every update. Third, it is \emph{co-designed}: the SNNs are meant to be trained with the response of the metasurface and the measured characteristics of the switching circuit in the loop, rather than with an idealized phase-shift model. We refer to these models as physics-aware SNNs.

The architecture does not prescribe a specific chip for the neuromorphic control layer. Ideally, it is realized with a native neuromorphic processor, such as Intel Loihi~2, SpiNNaker, BrainChip Akida, or SynSense Speck/Xylo, which executes SNNs in a fully event-driven manner, with different trade-offs in neuron count, on-chip learning, and input/output interfaces. Since none of these processors has yet been integrated into an RIS controller, two approximations offer a practical path. The first is a low-power edge-AI accelerator, e.g., one based on digital in-memory computing, that executes the SNNs in a time-unrolled, quantized form on conventional arithmetic. It sacrifices part of the event-driven energy savings, but offers mature toolchains and rich input/output for validating the complete loop. The second is a custom neuromorphic core designed on an FPGA, in which spiking neurons and spike routing are implemented in programmable logic. It retains event-driven neuron updates and gives full control over the timing of the interface to the switching circuit, at the cost of hardware design effort and of the number of neurons that the FPGA fabric can host~\cite{karamimanesh_fpga_2025}. Because the models are kept identical across these options, they can migrate to native neuromorphic silicon as its integration matures.

\subsection{Hardware Architecture and Switching Circuit}\label{sec:hw}

The SDR front-end feeds RSSIs or CSI to the neuromorphic controller, which outputs the target configuration as a configuration word. Fig.~\ref{fig:hw} depicts a reference implementation of the actuation and metasurface layers, which rests on four architectural choices.

\emph{Modularity.} Instead of one large board, the surface is assembled from tiles with a common footprint, so that it can grow and take the shape of its mounting area. Each tile stacks an RF module, which carries the unit cells, on a digital switching module (Fig.~\ref{fig:hw}(b)), so that the costly low-loss laminate is confined to the RF module, whereas the switching module uses standard FR4. Because a finer phase resolution rapidly increases the complexity of the switching hardware and puts its response time at risk, the tiles use one-bit or two-bit elements. In the reference implementation, a tile measures 95~mm~$\times$~95~mm and holds either $4\times4$ one-bit cells of 23~mm or $3\times3$ two-bit cells of 30~mm.

\emph{Distributed actuation.} The central controller only computes and sends the configuration word, and each tile sets its own cells. In the reference implementation, a low-cost microcontroller on each switching module (RP2354A) drives the cells through line drivers (74LVC244), keeps its own part of the word, and forwards the rest to the next tile over a serial peripheral interface (SPI) link at 20--40~MHz. Because every tile regenerates the link, the chain needs no cables and can turn straight, left, or right (Fig.~\ref{fig:hw}(a)); twenty tiles, for instance, provide 320 one-bit elements.

\emph{Self-description.} Every tile reports the type of its downstream neighbor upstream, so that the controller learns the layout of the surface and maps the configuration word onto element positions.

\emph{Update budget.} The target is a full update of the surface within 50~$\mu$s. For instance, the configuration of 400 one-bit elements, i.e., 25 tiles, is a 50-byte word, which an SPI link at 20~MHz transfers in 20~$\mu$s. This leaves about 1.2~$\mu$s of forwarding delay per tile, so each tile must pass the word on as it arrives rather than after receiving it in full, and all tiles must apply their new settings together, e.g., on a common update command. Even with zero forwarding delay, the target limits a chain to about 60 one-bit tiles at 20~MHz, so larger surfaces need faster links or several chains. With the actuation path this fast, the inference latency of the controller, rather than the switching hardware, becomes the bottleneck of the loop, which is precisely the part that the neuromorphic controller targets. These timescales differ: 0.1--1~ms is the IMT-2030 research target for over-the-air latency, 50~$\mu$s is the time to actuate the surface, and the beam-update interval depends on user speed, from 10~ms in the example below to about 100~ms for the AGVs above.
% [TODO before submission] Confirm with WP3.2 how the tiles forward the word (cut-through or
% store-and-forward) and how they switch together without latches; adjust the update-budget
% paragraph above.

Three design guidelines follow for the actuation layer. First, \emph{timing and testability}: the controller--tile link, including the SPI timing, the operating-system latency, and the forwarding logic, should be validated before the modules are laid out; power- and signal-integrity analysis should set the decoupling of each module, since switching many cells at once draws transient currents that cause simultaneous switching noise~\cite{chun_ssn_2001}; and every module should be tested before it enters a surface. Second, \emph{RF isolation}: the control lines that reach every unit cell can couple to the RF field, so the modules must keep all ports decoupled and be validated in a full-wave EM solver with and without the unit cells. Third, \emph{hardware-in-the-loop learning}: parameters measured at the control ports of the fabricated modules are fed back into the training of the neuromorphic algorithms, which is what makes the SNNs physics-aware.

\subsection{Software Stack: SNN and SRL}
The software stack follows a train-offline, deploy-on-device flow. The SNN and SRL models are designed and trained in a PyTorch-based environment. Instead of generic architectures, the models embed the physics of the wireless system, namely the metasurface response and the channel model, which leads to physics-aware SNNs and SRL agents. They are trained on simulated and public datasets and assessed by Monte Carlo simulation over the channel statistics. The models with the best trade-off between EE and complexity are exported to the ONNX format and compiled for the target platform with its own toolchain, i.e., the vendor toolchain of a neuromorphic chip or edge-AI accelerator, or a hardware-description flow for a custom FPGA core. The same flow serves every function executed by the NPU, i.e., position estimation and prediction, beam tracking, and secure beamforming, and running the same models on the different platforms allows a like-for-like comparison of their latency and energy.

%=====================================================================
\section{Design Principles and Case Studies}\label{sec:design}
%=====================================================================

Having described the hardware and software components of NeuroCIM, we now examine two fundamental aspects that determine the practical performance of the proposed architecture. First, the metasurface must provide sufficient EM tuning capability with minimal power consumption and fast response. Second, the neuromorphic controller must process channel observations and determine appropriate configurations with high EE. We therefore investigate the EM characteristics of the proposed metasurface and the computational efficiency of SNNs through an EM case study and an indicative energy estimate.

\subsection{Metasurface Design}\label{sec:em}

\begin{figure}[!t]
\centering
\includegraphics[width=\columnwidth]{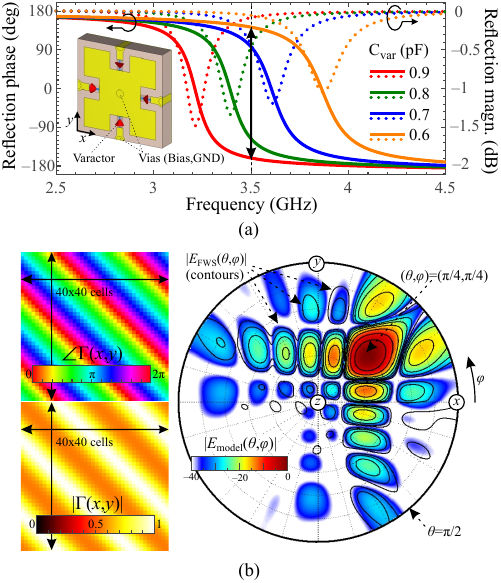}
\caption{EM analysis of the metasurface: (a)~unit-cell reflection coefficient; (b)~beam steering with a $16\lambda^2$ aperture.}
\label{Fig:EM}
\end{figure}

The NeuroCIM metasurface is a reflective, electrically tunable high-impedance surface. Its design follows the well-established flow from the unit cell to the periodic supercell and the finite aperture~\cite{Pitilakis2021}.

\emph{Unit cell.} Beyond the one- and two-bit elements of the reference hardware, the architecture also accommodates holographic, i.e., quasi-continuous, phase control with varactors, which we examine here as the high-resolution end of the design space. This cell is not yet integrated with the tiles: it is smaller than their cells, needs analog bias outputs on the switching module, and its finer control words would exceed the 50~$\mu$s target, which therefore applies to the one- and two-bit tiles only. Fig.~\ref{Fig:EM}(a) shows an example design of a dual-polarized unit cell for the 3.5~GHz band (inset), together with its simulated reflection phase and magnitude at normal incidence for four values of the varactor capacitance. In the cell, four Skyworks SMV1430 varactors are placed symmetrically in indents along the edges of a square copper patch on a 1.52~mm Rogers RO4350B substrate, with a cell width of 8.5~mm ($\lambda/10$ at 3.5~GHz). Tuning the varactor capacitance from 0.9 to 0.6~pF shifts the resonance from 3.2 to 3.9~GHz, so that the reflection phase at 3.5~GHz can be tuned continuously from $-150^\circ$ to $+150^\circ$, i.e., over more than the $270^\circ$ that holographic operation requires, with a reflection loss below 1.5~dB. Two properties make varactors a good match for a neuromorphic controller: reverse-biased varactors draw negligible current, in contrast to forward-biased PIN diodes, and they are expected to settle in less than 100~ns, a limit set by the RC time constant of the bias network. The metasurface is therefore far faster than any channel variation, and the speed of the RIS is dictated by the controller and the switching circuit.

\emph{Finite aperture.} The sub-wavelength $\lambda/10$ pitch enables fine control of the angular position of the beams and nulls, which secure beamforming needs, at the price of more tunable elements and stronger inter-cell coupling. Full-wave simulation of the entire aperture is prohibitive, so we compute the scattering with a physical-optics model that assigns to each cell the reflection coefficient of the periodic unit cell through a look-up table~\cite{Ntokos2025}. Fig.~\ref{Fig:EM}(b) shows a $40\times40$-cell aperture ($16\lambda^2$) that steers a normally incident wave toward $(\theta,\varphi)=(\pi/4,\pi/4)$. Its left insets show the phase (top) and magnitude (bottom) of the reflection coefficient assigned to each cell, and the far-field pattern computed with the model (color map) agrees very well with full-wave simulation (black contours). Such a fast and accurate model is a key enabler of NeuroCIM, as it can generate the training data of the physics-aware SNNs and act as a digital twin of the surface.

The EM results show that a varactor-loaded surface can provide the required phase range, at least at normal incidence. Nevertheless, the intrinsic tuning speed of the metasurface alone does not determine the overall RIS reconfiguration time. The controller must also efficiently process channel observations, estimate the user positions, and deliver the corresponding configuration to the switching circuitry. We therefore examine the computational requirements of SNN-based user positioning as a representative inference task within the NeuroCIM architecture.

\subsection{Energy-Efficient Spiking Inference: An Indicative Example}\label{sec:ee}

\begin{figure}[!t]
    \centering
    \includegraphics[width=\columnwidth]{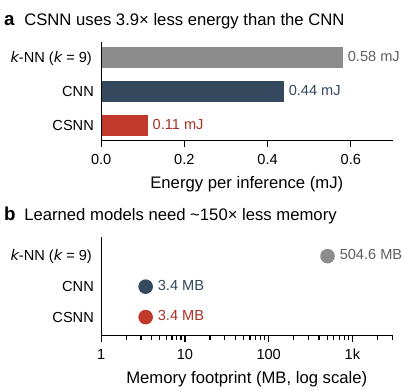}
    \caption{Cost of three user-positioning models: (a)~energy per inference; (b)~memory footprint.}
    \label{fig:cost_breakdown}
\end{figure}

Energy is where SNNs differ most from conventional networks. An ANN performs a multiply--accumulate (MAC) operation for every synapse at every inference, whereas an SNN performs a much cheaper accumulate (AC) operation only when a spike arrives; with sparse spiking activity, the number of operations drops further. With an activity-based energy model of the Loihi processor, Henkes \emph{et al.} estimated up to $120$--$238\times$ less energy than GPU execution of the non-spiking counterparts~\cite{henkes_spiking_2024}.

To give a first indication of what spiking inference could save in NeuroCIM, we estimate the cost of CSI-based user positioning, the inference task that feeds proactive beam tracking. The example is deliberately simple: a base station at 30~GHz without an RIS, and energies estimated from operation counts rather than measured, so it indicates orders of magnitude rather than final figures. Fig.~\ref{fig:cost_breakdown} compares three models that map the CSI tensor to a position estimate: $k$-nearest-neighbor ($k$-NN) fingerprinting with $k=9$, the best value in a sweep; a convolutional neural network (CNN); and a convolutional SNN (CSNN) with the same number of layers and neurons per layer as the CNN, trained under the same regime. Because its input is continuous-valued, the CSNN still performs a small share of MAC operations (2.4\%). The CSNN requires about $3.9\times$ less energy per inference than the CNN and about $5.2\times$ less than $k$-NN, which additionally needs to store a fingerprint database of about 0.5~GB, about 150 times the 3.4~MB of either network (Fig.~\ref{fig:cost_breakdown}(b)). The price is accuracy: the 90th-percentile positioning error is about 0.23~m for the CSNN and 0.12~m for the CNN, still about $2.8\times$ lower than that of $k$-NN but well above the 1--10~cm target of IMT-2030.

\begin{figure}[!t]
    \centering
    \includegraphics[width=\columnwidth]{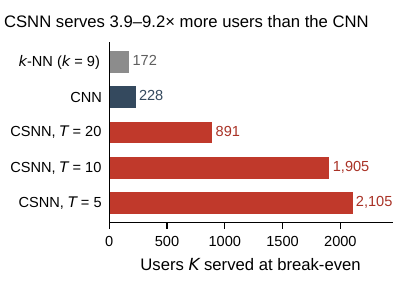}
    \caption{Number of users $K$ at which the total inference power of each model reaches the 10~W baseline power of the controller (10~ms beam updates; $T$: SNN time steps).}
    \label{fig:breakeven_users}
\end{figure}
Fig.~\ref{fig:breakeven_users} translates energy per inference into power. With one inference per user every 10~ms, an interval set by the beam coherence time of position-based tracking rather than by the much shorter channel coherence time, the CSNN draws about 11~mW per user and the CNN about 44~mW. Against the 10~W controller baseline assumed in this example, inference becomes the dominant load at about 891 users for the CSNN, compared with 228 for the CNN and 172 for $k$-NN. For a few users the saving is therefore small; it matters when one controller serves many users, or when the controller itself is milliwatt-class, as envisaged for battery-powered surfaces, where inference dominates from a few users onward. Reducing the number of SNN time steps $T$ from 20 to 10 or 5 raises the break-even point to about 1,905 and 2,105 users, with 90th-percentile errors of about 0.28 and 0.24~m; this non-monotonic trend points to run-to-run variation, which several training seeds would resolve. Whether one controller can collect CSI and run inference for hundreds of users within 10~ms is not addressed here. Once the inference power is accounted for, the CSNN preserves about 97.5\% of the EE of a genie-aided system that knows the exact user positions, compared with about 91\% for the CNN and 88\% for $k$-NN. These estimates count arithmetic operations only; memory reads could roughly halve the advantage of the CSNN, which has to be confirmed by measurements on the NPU itself.
% [TODO before submission] Confirm against your own results: 30 GHz base station without an RIS,
% 10 W controller baseline, 90th-percentile errors (CSNN 0.23 m, CNN 0.12 m; T=10 0.277 m,
% T=5 0.244 m) and "memory reads could roughly halve the advantage". These values were read
% from arXiv:2609.06252. If that preprint stays online, mention it in the cover letter.
% [TODO before submission] Add a one-sentence power budget (SDR front-end, NPU or accelerator,
% RP2354A microcontrollers, 74LVC244 drivers) from the datasheets, if the partners can supply it.

%=====================================================================
\section{Challenges and Research Directions}\label{sec:challenges}
%=====================================================================

We close with the main challenges raised by NeuroCIM, in order of priority, each with a measurable target.

\subsection{Neuromorphic-Controlled RIS Design}
The suitability of native neuromorphic platforms depends on whether the selected SNN can be mapped onto the hardware and whether the controller can drive the switching circuitry efficiently, since the input/output path to hundreds of bias lines can dominate the loop latency. The first target is a measured loop, from CSI to a reconfigured surface, within one 10~ms beam-update interval, with the inference energy, including memory access and interfaces, confirmed on hardware.

Nevertheless, several aspects of the NeuroCIM architecture require further investigation. In particular, the impact of hardware-dependent inference latency, memory-access overhead, and input/output interfacing on the overall energy efficiency and responsiveness of the RIS controller remains to be quantified. Future research should investigate the co-optimization of neuromorphic processing and distributed RIS control, supported by hardware-in-the-loop experiments, to establish the feasibility and scalability of the proposed architecture under realistic operating conditions.

\subsection{Metasurface Design for Neuromorphic Control}
The tile and unit-cell designs must first be aligned: either the one- and two-bit cells are simulated together with the seams between tiles, or analog drivers are designed for quasi-continuous cells. Oblique incidence, operational and angular bandwidth, phase-quantization loss, and null depth, on which secure beamforming relies, still have to be characterized. Embedding sensing elements in the aperture would make the surface truly ``intelligent,'' but shared-aperture devices interfere with one another, suppressing inter-cell coupling often conflicts with space-time modulation, and every extra bit of phase resolution enlarges the switching module and lengthens its update.

Further investigations are also required to establish the compatibility between the proposed modular switching architecture and different metasurface technologies, particularly when transitioning from discrete phase configurations to quasi-continuous control. The effects of mutual coupling, oblique incidence, fabrication tolerances, and control-line parasitics on the overall electromagnetic response should be systematically evaluated. Moreover, the joint optimization of the unit-cell geometry, switching circuitry, and neuromorphic control strategy remains an important open research direction.

\subsection{SNN Design and Inference Efficiency}
Conventional RIS optimization must be reformulated to exploit the event-driven nature of SNNs within the limited neurons, memory, and area of neuromorphic processors. Whether trained directly or converted from ANNs, SNNs must preserve accuracy at low complexity, and spike encoding, sparse activation, and online learning must be designed accordingly. The target is to close the gap of the indicative example, i.e., to reach the 0.12~m error of the CNN with $T\leq20$, and in the longer run to approach the centimeter-level target of IMT-2030.

An important open challenge is to improve the positioning accuracy of SNN-based models without compromising their computational and energy advantages. In particular, the potential of temporal information integration, adaptive spike encoding, and physics-informed training strategies should be further investigated under realistic mobility, blockage, and multipath propagation conditions. Furthermore, the energy savings estimated from computational operation counts need to be validated through measurements on actual neuromorphic hardware, including memory accesses and data-transfer overhead.

\subsection{SRL for Real-Time Adaptation}
Although SRL is a promising framework for autonomous RIS control~\cite{chrysovergis_srl_2025}, current spiking reinforcement-learning approaches need long training times to converge. This makes online adaptation difficult precisely where RIS-assisted systems need it: under user mobility, channel variations, and interference, and under the hard real-time constraints of HRLLC and dense multi-user scenarios. The target is SRL policies that adapt within the beam coherence time while preserving the EE of neuromorphic computing.

Additional research is required to address the convergence, stability, and sample efficiency of SRL algorithms in highly dynamic wireless environments. In particular, the ability of neuromorphic agents to adapt to previously unseen channel conditions, multiple mobile users, and rapidly changing blockage patterns requires systematic investigation. Another important direction is the development of distributed and multi-agent SRL strategies that enable coordinated control of multiple RISs while satisfying strict latency and energy constraints.

\subsection{Physical Layer Security and HRLLC in NeuroCIM-Assisted Systems}
Improving the reliability of a legitimate link may also improve its interception by adversarial nodes, so RIS-assisted systems face a security--reliability trade-off. NeuroCIM opens opportunities for adaptive secure beamforming and phase-shift optimization through SNN- and SRL-based control. Open problems include locating passive eavesdroppers, secrecy-rate optimization with multiple MUEs, and robust operation under HRLLC requirements; the target is secure configurations that are updated as fast as the beam-tracking ones.

The practical effectiveness of these approaches remains to be investigated under realistic adversarial scenarios, particularly in the presence of passive eavesdroppers, imperfect channel state information, and multiple legitimate and malicious users. Further studies should quantify the trade-off between secrecy rate, communication reliability, positioning uncertainty, and control energy. In addition, the robustness of SNN- and SRL-based policies against rapidly changing interference and adversarial behavior needs to be established before their deployment in security-critical and ultra-reliable wireless applications.

%=====================================================================
\section{Concluding Remarks}
%=====================================================================

This article introduced NeuroCIM, an architecture for intelligent metasurfaces in which a neuromorphic processing unit takes over the inference of the central controller and closes the sense--infer--actuate loop at the RIS. We identified the use cases in which a fast and frugal controller matters most, namely hyper-reliable links for mobile users and industrial IoT devices, coverage expansion, secure connectivity, and sensing-assisted operation, mapped them to the IMT-2030 usage scenarios, and described the hardware and software building blocks, including a modular switching circuit whose daisy-chained one- and two-bit tiles target a full update of the surface within 50~$\mu$s. EM simulations show that a varactor-loaded, $\lambda/10$ unit cell offers quasi-continuous phase control over $300^\circ$ at 3.5~GHz, with settling expected below 100~ns and negligible bias power. Indicative energy estimates for CSI-based user positioning suggest that a spiking model needs about a quarter of the inference energy of an equally sized CNN, at about twice its positioning error, a saving that matters most when one controller serves many users or is itself milliwatt-class. Aligning the tile and unit-cell designs, measuring these gains on hardware, closing the accuracy gap, and demonstrating prediction, SRL, and secure beamforming remain the key steps toward deployable neuromorphic-controlled intelligent metasurfaces.

\bibliographystyle{IEEEtran}
\bibliography{IEEEabrv, Ref}

\vfill
\end{document}